\documentclass[twocolumn,9pt]{article}

\usepackage[T1]{fontenc}

\usepackage[square,numbers,sort&compress,comma]{natbib}

\usepackage{amsmath}
\usepackage{amssymb}
\usepackage{caption}
\usepackage{graphicx}
\usepackage{latexsym}
\usepackage[utf8]{inputenc}
\usepackage{times}
\usepackage{tabularx}
\usepackage{xcolor}

\usepackage{multirow}
\usepackage{geometry}
\usepackage{enumitem}
\usepackage[version=4]{mhchem}

\usepackage[hidelinks]{hyperref}
\usepackage{float}

\usepackage{dblfloatfix}
\usepackage{subcaption}
\usepackage{booktabs}
\usepackage{makecell}
\usepackage{placeins}

\topmargin - 12pt
\renewenvironment{abstract}
              {
               \small
               {\bfseries \abstractname}
               \par
               \vspace{10pt}
              }

\renewcommand\abstractname{Abstract}

\newcommand{\nomenclature}
              [1]
              {
               \bgroup
               \flushleft
               \small\bf
               #1
               \par
               \egroup
              }

\renewcommand{\section}
              [1]
              {
               \bgroup
               \flushleft
               \small\bf
               \refstepcounter{section}
               \arabic{section}. #1
               \par
               \egroup
              }

\renewcommand{\subsection}
              [1]
              {
               \bgroup
               \flushleft
               \small\em
               \refstepcounter{subsection}
               \arabic{section}.
               \arabic{subsection}. #1
               \par
               \egroup
              }

\renewcommand{\subsubsection}
              [1]
              {
               \bgroup
               \flushleft
               \small\em
               \refstepcounter{subsubsection}
               \arabic{section}.
               \arabic{subsection}.
               \arabic{subsubsection}. #1
               \par
               \egroup
              }

  \newcommand{\acknowledgement}
              [1]
              {
               \bgroup
               \flushleft
               \small\bf
               #1
               \par
               \egroup
              }

  \newcommand{\sectionbib}
              [1]
              {
               \bgroup
               \flushleft
               \small\bf
               #1
               \par
               \egroup
              }

\makeatletter
\def\ps@firstpage{%
  \let\@oddhead\@empty
  \let\@evenhead\@empty
  \def\@oddfoot{\vbox{\hrule width \textwidth height 0.4pt\kern 3pt\hbox to \textwidth{\footnotesize\itshape Accepted for oral presentation at the 41st International Symposium on Combustion (Kyoto, Japan, 2026).\hfill\normalfont\small\thepage}}}%
  \let\@evenfoot\@oddfoot
}
\makeatother

\begin{document}

\small
\baselineskip 10pt

\setcounter{page}{1}
\title{\LARGE \bf {Retrospective Deep-Learning Analysis of Ammonia Kinetic Models Reveals a Convergent Kinetic Backbone}}

\author{\large Yuntian Zhou$^{a}$, Pengxiao Lin$^{c}$, Zhiwei Wang$^{c}$, Zhi-Qin John Xu$^{c}$,\\ Tianhan Zhang$^{b,*}$, Zheng Chen$^{a}$ \\[10pt]
        {\footnotesize \em $^a$CCSE, SKLTCS, HEDPS, School of Mechanics and Engineering Science, Peking University, Beijing, 100871, China}\\[-5pt]
        {\footnotesize \em $^b$School of Astronautics, Beihang University, Beijing, 100191, China}\\[-5pt]
        {\footnotesize \em $^c$Institute of Natural Sciences, School of Mathematical Sciences, Shanghai Jiao Tong University, Shanghai, 200240, China}\\[-5pt]}

\date{}

\twocolumn[\begin{@twocolumnfalse}
\maketitle
\rule{\textwidth}{0.5pt}
\vspace{-5pt}

\begin{abstract}

Recent \ce{NH3} and \ce{NH3}/\ce{H2} detailed kinetic mechanisms have expanded rapidly, yet significant discrepancies in pathway structure and rate parameters continue to hinder robust prediction and practical deployment. Here we revisit ammonia kinetic modeling from a retrospective perspective and ask which species and pathways constitute the irreducible kinetic core consistently retained across modern mechanisms. We apply a unified two-stage deep-learning workflow---mechanism reduction (DeePMR) followed by parameter optimization (DeePMO)---to seven widely used \ce{NH3} and \ce{NH3}/\ce{H2} models. Using NUIG\_2024 as a representative parent, we obtain an 18-species optimized skeletal model, NUIG$_{op}$, that maintains mean relative errors below 25\% for ignition delay time and below 15\% for laminar flame speed over broad conditions (T = 1000--2500\,K, P = 0.5--20\,atm, $\phi$ = 0.5--2.0), while providing 1.28$\times$ and 3.05$\times$ speedups, respectively. Extending the pipeline to all seven mechanisms shows that optimization consistently suppresses reduction-induced errors without sacrificing the computational speedups achieved during reduction. Species--reaction network analysis and similarity metrics reveal a target-conditioned convergent N--H--O backbone shared across the simplified ammonia mechanisms, increasing pathway overlap from 29\% in the detailed models to 67\% in the skeletal ones. The same framework also identifies a conserved \ce{C1}--\ce{C2} backbone in foundational \ce{CH4} mechanisms and recurrent C--N cross-talk pathways in \ce{CH4}/\ce{NH3} blends, indicating that independent mechanism-development traditions are converging toward a common, physically grounded kinetic scaffold that can serve as a robust reference for cross-fuel modeling. Finally, the DeePMO-trained surrogate provides an objective-consistent sensitivity diagnostic obtained directly from the optimization-trained response surface; its reaction rankings agree with conventional perturbation analysis and help interpret which rate parameters govern the optimization landscape under the same targets and conditions used for optimization.
\end{abstract}
\vspace{10pt}
{\bf Novelty and significance statement}

\vspace{10pt}
This work presents a novel retrospective deep-learning framework that integrates mechanism reduction and parameter optimization to extract consensus chemistry from combustion models. Applied to seven \ce{NH3} and \ce{NH3}/\ce{H2} mechanisms, it reveals a convergent N--H--O backbone comprising 18 species retained across most simplified mechanisms and their connecting pathways. The same workflow also identifies a conserved \ce{C1}--\ce{C2} core in \ce{CH4} mechanisms and recurrent C--N cross-talk pathways in \ce{CH4}/\ce{NH3} blends, providing a practical route for compact skeletal mechanisms and a data-driven strategy for uncovering shared kinetic cores across fuels.

\vspace{5pt}
\parbox{1.0\textwidth}{\footnotesize {\em Keywords:} \ce{NH3}/\ce{H2} kinetics; deep learning; model reduction; kinetic parameter optimization; sensitivity analysis}
\rule{\textwidth}{0.5pt}
*Corresponding author. Email: thzhang@buaa.edu.cn
\vspace{5pt}
\end{@twocolumnfalse}]
\thispagestyle{firstpage}

\section{Introduction\label{sec:introduction}} \addvspace{10pt}

Ammonia (\ce{NH3}) blended with hydrogen (\ce{H2}) is attracting increasing attention as a carbon-free fuel~\cite{Kobayashi2019Review}, offering the dual benefits of zero direct \ce{CO2} emissions and mitigation of ammonia's inherent drawbacks---low flame speed and high ignition energy~\cite{Xie2024Counterflow,Chen2026Review}. Over recent decades, substantial advances have been achieved in \ce{NH3} and \ce{NH3}/\ce{H2} chemical kinetics: foundational nitrogen chemistry frameworks were established~\cite{miller1989mechanism}, reaction pathways were refined across wide temperature ranges~\cite{mathieu2015experimental,glarborg2018modeling,otomo2018chemical}, low-temperature oxidation and key radical roles were elucidated~\cite{stagni2023h,stagni2023low}, performance was validated under elevated pressures and hydrogenation conditions~\cite{mei2020exploration,mei2021enhancement}, and comprehensive cross-mechanism evaluations were conducted~\cite{zhu2024combustion,girhe2024ammonia}.

Nevertheless, hierarchical development of kinetic models for \ce{NH3}/\ce{H2} combustion faces persistent challenges. Species counts vary widely across mechanisms, complicating the identification of essential intermediates; rate parameters for critical reactions often differ by orders of magnitude; and predictions of ignition delay times (IDT), laminar flame speeds (LFS), and other key targets exhibit significant discrepancies among leading models. This variability has driven efforts toward ever more granular elementary kinetics in pursuit of comprehensive descriptions. Here, we adopt a \textit{retrospective} perspective to address a fundamental question: \textit{What is the irreducible kinetic core shared across existing \ce{NH3}/\ce{H2} mechanisms, and how can it guide future model development}? Unlike prior retrospective studies that rely mainly on performance-based comparisons---which may mask underlying differences in reaction pathways and network topology---identifying this consensus core clarifies the essential chemistry underlying \ce{NH3}/\ce{H2} combustion. It provides an objective benchmark for model evaluation, a principled foundation for reduction, and a compact, structurally informed foundation for practical simulation and optimization.

Neural-network surrogates are widely used in multiscale chemical-kinetic modeling and analysis~\cite{Zhang2022Sampling,Wang2024Dominant,Wang2025Conservation,Yao2025Multiscale,Yi2025Scaling,Wang2026ZND}. To extract such a compact kinetic core of essential species and reactions, we propose a systematic deep learning (DL)-based framework. We apply a unified two-stage workflow---advanced model reduction (DeePMR)~\cite{wang2024deep} followed by parameter optimization (DeePMO)~\cite{lin2025deepmo}---to seven widely adopted \ce{NH3} and \ce{NH3}/\ce{H2} mechanisms. This consistent treatment establishes a controlled comparative framework, isolating model-specific design choices from the intrinsic chemical requirements of the combustion system under study. Using species--reaction network graphs and quantitative similarity metrics, we monitor the emergence of structural consensus during reduction. Remarkably, despite diverse development histories, initial sizes, and species--reaction graph structures, all mechanisms converge to a shared kinetic core: a compact \ce{N}--\ce{H}--\ce{O} backbone with critical interconnecting reaction pathways. This independent convergence underscores that the identified backbone encapsulates fundamental features of \ce{NH3}/\ce{H2} combustion chemistry that are invariant across the target conditions considered here.

In the following, we make four main contributions. First, we establish a unified DeePMR + DeePMO pipeline for automated model reduction and parameter optimization. Second, using NUIG\_2024 as a representative parent, we develop NUIG$_{op}$, an 18-species optimized skeletal model that retains strong predictive accuracy while substantially reducing computational cost. Third, cross-mechanism analysis over seven ammonia models reveals a shared N--H--O backbone, while companion studies on \ce{CH4} and \ce{CH4}/\ce{NH3} systems support the broader applicability of the framework. Finally, the DeePMO-trained DNN surrogate can be reused for an objective-consistent sensitivity diagnostic, in which reaction-level sensitivities are extracted from the Jacobian of the optimization-trained response surface under the same targets, weights, and conditions used for optimization, providing an interpretable view of the learned parameter--response mapping rather than a faster substitute for conventional sensitivity analysis.

\section{Methods and Implementation\label{sec:methods}} \addvspace{10pt}

Figure~\ref{fig:workflow} summarizes the proposed two-stage deep learning pipeline. In Stage 1, \textbf{DeePMR Reduction} identifies a minimal yet predictive species set; in Stage 2, \textbf{DeePMO Optimization} refines the associated kinetic parameters. Both stages rely on a deep neural network (DNN) and follow a shared iterative \textbf{Label $\to$ Train $\to$ Explore} loop.

\subsection{Stage 1: DeePMR Reduction\label{subsec:reduction}} \addvspace{10pt}

\begin{figure}[!t]
\centering
\includegraphics[width=\linewidth]{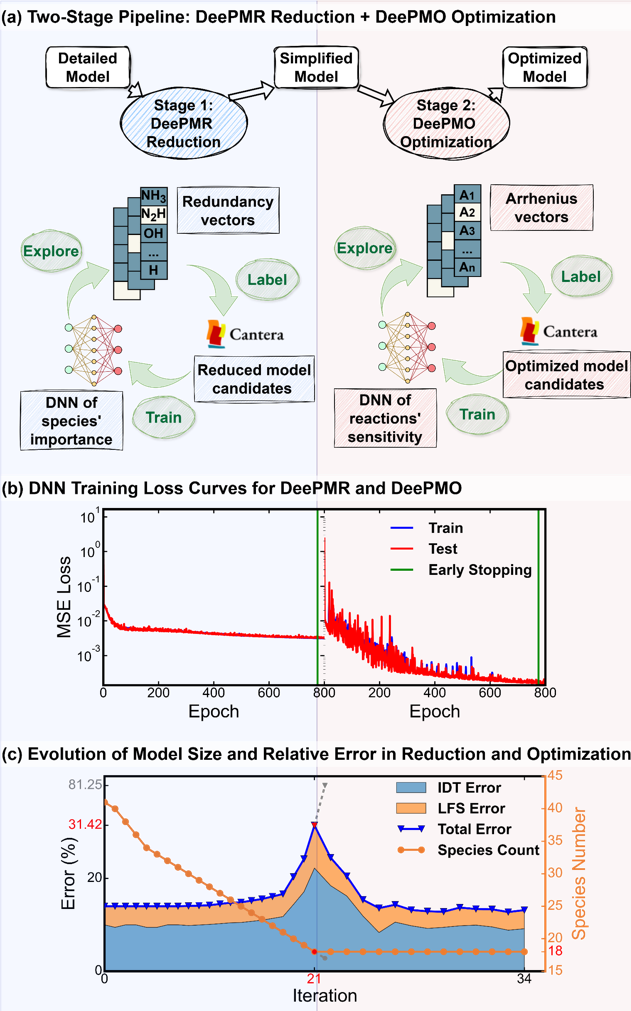}
\caption{\footnotesize Overview of the two-stage framework and its iterative learning procedure. (a) Schematic of the DeePMR reduction stage and the DeePMO optimization stage. (b) DNN training loss curves for DeePMR and DeePMO. (c) Evolution of model size and relative error during reduction and optimization: the reduction stage (iterations 0--21) terminates at the red marker immediately before the gray-marker error escalation, while the optimization stage (iterations 22--34) progressively reduces IDT (blue) and LFS (orange) errors until convergence.}
\label{fig:workflow}
\end{figure}

\textbf{Method.} DeePMR~\cite{wang2024deep} represents each candidate simplified mechanism using a binary redundancy vector, where 1 denotes a retained species and 0 denotes a removed species. Each iteration proceeds as follows: (i) \textit{Label}: The DNN predicts the expected reduction error of each candidate subset and prioritizes promising subsets, which are then evaluated in Cantera~\cite{goodwin2018cantera}; the resulting relative errors with respect to the detailed mechanism are used as labels. Here, the reduction error used for labeling candidate skeletal mechanisms is defined with respect to the corresponding parent detailed mechanism over the reduction target set, rather than directly with respect to experimental data. (ii) \textit{Train}: The DNN is updated using the expanded pool of labeled candidates to learn the mapping from redundancy vectors to reduction errors. (iii) \textit{Explore}: High-performing samples are perturbed using a genetic algorithm to generate new candidate subsets for the next iteration. Reduction stops at the last compact model before error escalation: stop when aggregate reduction error exceeds 50\% and is >1.5$\times$ the previous step, or exceeds 100\%; the final simplified mechanism is the previous compact model. In Fig.~\ref{fig:workflow}(c), the final simplified model is selected at the red marker immediately before the gray-marker error surge.

\textbf{Implementation.} Reduction accuracy is evaluated using five targets: ignition delay time (IDT), adiabatic equilibrium temperature (0D\_T$_{\text{eq}}$), perfectly stirred reactor temperature (PSRT), PSR extinction residence time (PSR$_{\text{ex}}$), and PSR concentrations (PSR$_{\text{con}}$) of \ce{NO} and \ce{N2O}. These quantities are sampled over T = [1000--2500\,K], P = [0.5--20\,atm], and $\phi$ = [0.5--2.0].

\subsection{Stage 2: DeePMO Optimization}\label{subsec:optimization} \addvspace{10pt}

\textbf{Method.} DeePMO~\cite{lin2025deepmo} adopts the same iterative \textbf{Label $\to$ Train $\to$ Explore} paradigm as DeePMR, but operates in kinetic-parameter space rather than species space. The key distinction lies in encoding: DeePMO parameterizes each candidate mechanism by a vector of Arrhenius pre-exponential factors, [A$_1$, A$_2$, \dots, A$_n$], enabling the DNN to learn the relationship between high-dimensional parameter perturbations and model performance metrics. During optimization, Arrhenius pre-exponential factors are varied within each elementary reaction's uncertainty range, preserving the physical plausibility of the resulting mechanism. In this work, DeePMO optimizes only the Arrhenius pre-exponential factors, while the temperature exponents and activation energies are kept unchanged. This choice preserves the temperature-dependence structure of the parent mechanism and provides a direct mapping between the prescribed uncertainty factor and the optimized rate-constant perturbation. Reaction-specific uncertainty factors were assigned following Huang et al.~\cite{huang2025uncertainty}; reactions not covered there were assigned a conservative default value of $f=0.5$. All retained elementary reactions, including H/O core reactions such as \ce{H + O2 <=> O + OH}, were allowed to vary within their prescribed uncertainty bounds unless explicitly excluded from the optimization set. When a dedicated kinetic evaluation provides substantially tighter bounds than the generic uncertainty factor, the reaction-specific value takes precedence. In particular, following Glarborg et al.~\cite{glarborg2018modeling}, the pre-exponential factor of each \ce{NH2 + NO} product channel (\ce{NH2 + NO <=> NNH + OH} and \ce{NH2 + NO <=> H2O + N2}) is constrained to within $\pm 10\%$ of its parent NUIG value; both channels are shifted by nearly the same amount in the optimized mechanism, so that the well-characterized \ce{NH2 + NO} branching ratio remains essentially unchanged.
The complete reaction-wise uncertainty factors and optimized parameter shifts are provided in the Supplementary Material.

\textbf{Implementation.} The DeePMO DNN is trained against 74 experimental targets, including IDT data at T = [1000--2038\,K], P = [1--20\,atm], $\phi$ = [0.5--2.0]~\cite{mathieu2015experimental,he2019auto}, and LFS data at T = [298--473\,K], P = [1--5\,atm], $\phi$ = [0.7--1.5], with \ce{H2} blending fractions of 0--80\%~\cite{mei2019experimental,han2020temperature,shrestha2021experimental,zitouni2023influence}.

\section{Model Validation\label{sec:validation}} \addvspace{10pt}

We next evaluate the predictive performance of the proposed two-stage workflow using the representative NUIG\_2024 mechanism~\cite{zhu2024combustion}, which was recently recommended by Girhe et al.~\cite{girhe2024ammonia}. The final optimized skeletal model, denoted as NUIG$_{op}$, is benchmarked against its parent detailed mechanism using experimental ignition delay time (IDT) and laminar flame speed (LFS) data. To quantify model accuracy, we use the mean relative error (MRE), defined as
\begin{equation}
\text{MRE} = (1/N) \sum_{i=1}^{N} |y_i^{\text{pred}} - y_i^{\text{exp}}| / y_i^{\text{exp}} \times 100\%
\label{eq:mre}
\end{equation}

\begin{figure*}[!t]
\centering
\includegraphics[width=\linewidth]{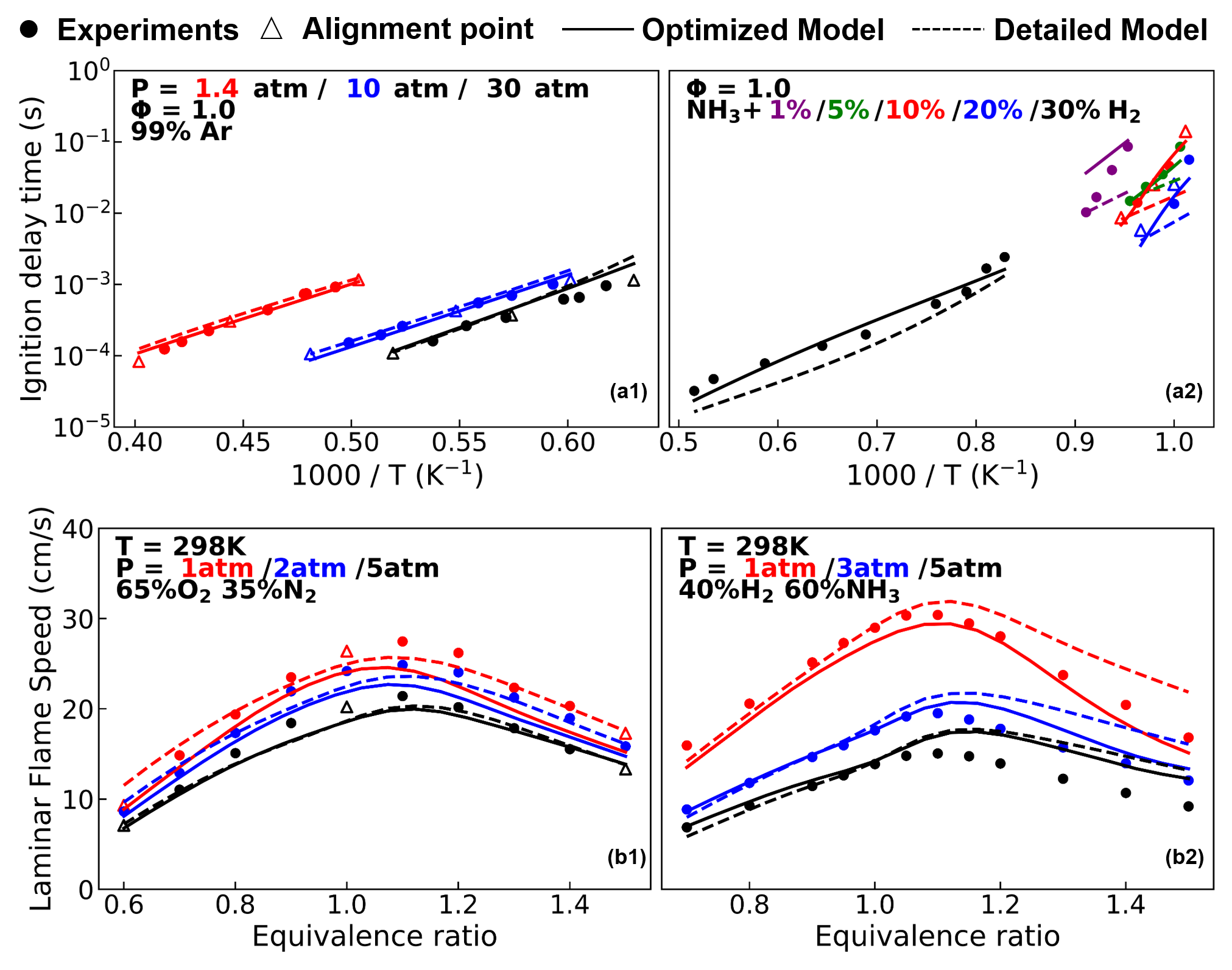}
\caption{\footnotesize Validation of the optimized skeletal model NUIG$_{op}$ against its parent detailed mechanism NUIG\_2024 using experimental IDT and LFS data. Open triangles denote ``Alignment'' data points included in the DeePMO optimization target set, whereas filled circles denote held-out validation points not used for optimization. Solid/dashed lines represent NUIG$_{op}$/NUIG\_2024. (a1) IDT of neat \ce{NH3} at $\phi$ = 1.0 and $P$ = 1.4, 10, and 30\,atm: symbols from Mathieu et al.~\cite{mathieu2015experimental}. (a2) IDT of \ce{NH3}/\ce{H2} blends at $\phi$ = 1.0 with 1\%, 5\%, 10\%, 20\%, and 30\% \ce{H2} addition. The 1\%, 5\%, 10\%, and 20\% \ce{H2}-blending series are from He et al.~\cite{he2019auto}, whereas the 30\% \ce{H2}-blending series is from Chen et al.~\cite{chen2021effect}. The 30\% \ce{H2}-blending series is at $P$ = 10\,atm, whereas the other \ce{H2}-blending series are at $P$ = 20\,atm. (b1) LFS of neat \ce{NH3} at $T$ = 298\,K: dots from Mei~\cite{mei2019experimental}. (b2) LFS of \ce{NH3}/\ce{H2} mixtures at $T$ = 298\,K: dots from Wang~\cite{wang2020experimental}.}
\label{fig:validationV2}
\end{figure*}

Figure~\ref{fig:validationV2}(a) compares the IDT predictions of NUIG$_{op}$ and NUIG\_2024 against experiments for both neat \ce{NH3} and \ce{NH3}/\ce{H2} mixtures. For neat \ce{NH3}, the optimized skeletal model reproduces the experimental trends across 1.4, 10, and 30\,atm with consistently improved agreement, especially at elevated pressure. The corresponding MRE decreases from 39.67\% for the detailed mechanism to 18.32\% for NUIG$_{op}$. For \ce{NH3}/\ce{H2} blends, the revised validation set includes multiple \ce{H2}-blending ratios, including 1\%, 5\%, 10\%, 20\%, and 30\% \ce{H2}. The MRE is reduced from 43.58\% for the parent mechanism to 19.04\% for NUIG$_{op}$. In Fig.~\ref{fig:validationV2}, open triangles denote ``Alignment'' data points included in the DeePMO optimization target set, whereas filled circles denote held-out validation points not used for optimization. NUIG$_{op}$ generalizes beyond the DeePMO optimization target set, as most of the plotted experimental data are held-out validation points. It also retains good predictive capability for the held-out 1\%, 5\%, and 30\% \ce{H2}-blending cases, indicating that the DeePMR + DeePMO workflow captures physically meaningful trends across \ce{H2}-blending levels and generalizes to conditions outside the optimization target set. Additional out-of-optimization IDT validation cases are provided in the Supplementary Material.

Figure~\ref{fig:validationV2}(b) shows the corresponding LFS validation results. For neat \ce{NH3}, NUIG$_{op}$ preserves the overall flame-speed profile, with the MRE changing from 5.09\% to 7.95\%. For \ce{NH3}/\ce{H2} mixtures, however, the optimized model yields a noticeable improvement, reducing the MRE from 13.12\% to 8.68\%. In particular, the optimized model better captures the elevated flame speeds induced by \ce{H2} addition over a broad equivalence-ratio range. Although the optimization does not improve every LFS case uniformly relative to the parent detailed mechanism, the overall LFS fidelity remains well preserved while the IDT accuracy is substantially enhanced.

\begin{figure*}[!t]
\centering
\includegraphics[width=\linewidth]{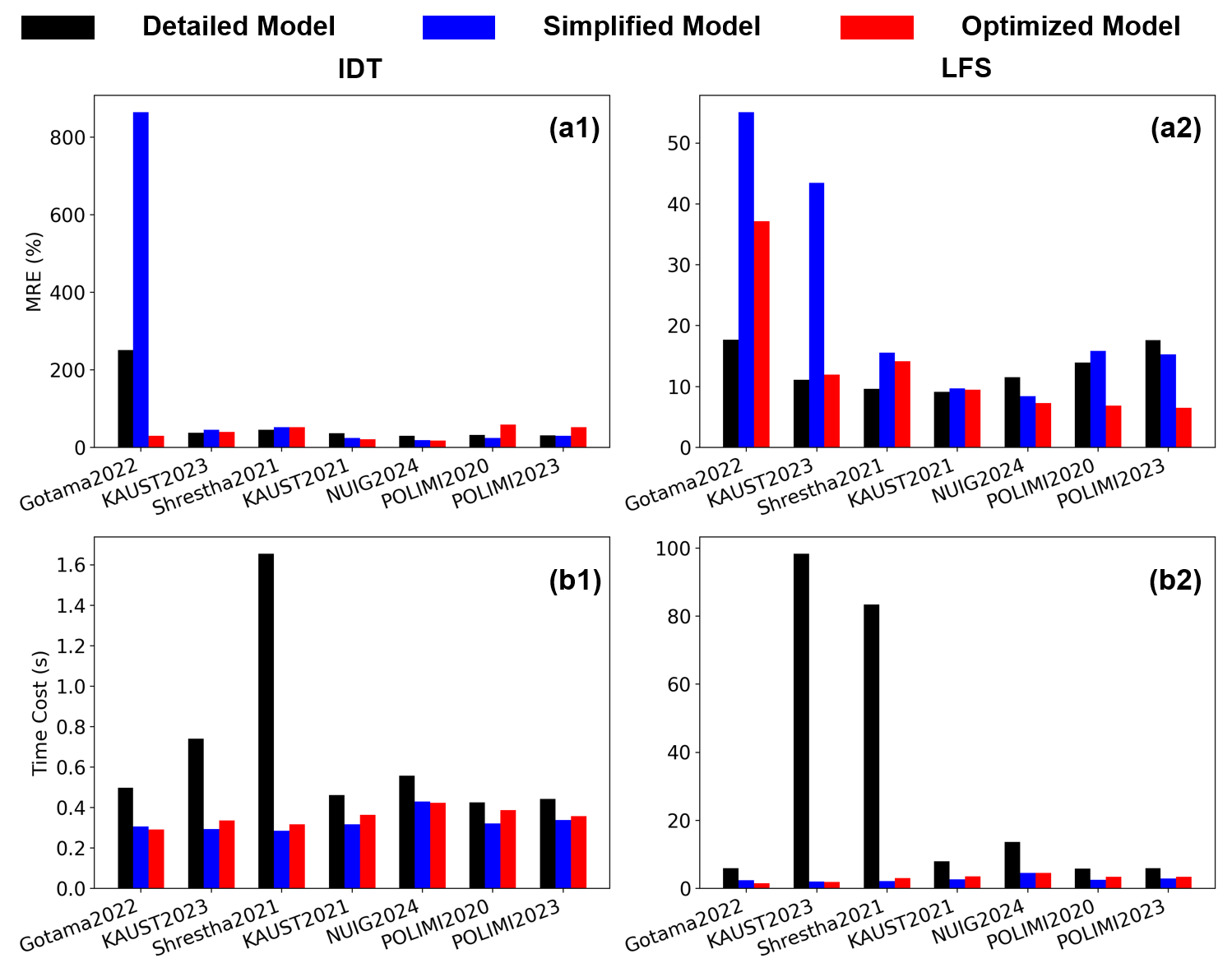}
\caption{\footnotesize Cross-mechanism validation of the proposed two-stage deep learning workflow over seven representative ammonia mechanisms. (a1-a2) Mean relative error (MRE, \%) of IDT and LFS predictions for the detailed (black), simplified (blue), and optimized (red) models. (b1-b2) Corresponding computational time cost (s) for IDT and LFS simulations.}
\label{fig:mre_timecost}
\end{figure*}

To further examine the robustness and generalizability of the proposed workflow, we extended the DeePMR + DeePMO pipeline from the reference NUIG\_2024 model to six additional widely used ammonia mechanisms: Shrestha\_2021\cite{shrestha2021experimental}, Gotama\_2022\cite{gotama2022measurement}, KAUST\_2021/2023\cite{zhang2021combustion,zhang2023combustion}, and POLIMI\_2020/2023\cite{stagni2020experimental,stagni2023low}. Figure~\ref{fig:mre_timecost} summarizes predictive accuracy and computational cost for the detailed models, the intermediate simplified models from DeePMR, and the final optimized skeletal models from DeePMO, evaluated on the same experimental IDT and LFS benchmark targets adopted in the DeePMO optimization stage. The MREs in Fig.~\ref{fig:mre_timecost} are therefore experimental validation errors for all three model levels, and should be distinguished from the internal DeePMR reduction error, which is evaluated relative to the parent detailed mechanism.

As shown in Fig.~\ref{fig:mre_timecost}(a1-a2), the intermediate simplified models generally exhibit increased MREs relative to their parent detailed mechanisms, which is expected because systematic reduction removes species and reactions that contribute to predictive fidelity. In some cases, this loss is pronounced, such as the IDT prediction of the simplified Gotama 2022 mechanism. Nevertheless, after DeePMO optimization, the red bars consistently drop relative to the blue bars, indicating substantial recovery of the lost accuracy. Across all seven mechanisms, the final optimized skeletal models achieve IDT and LFS errors comparable to, and in several cases even lower than, those of the original detailed mechanisms.

Figure~\ref{fig:mre_timecost}(b1-b2) shows that these accuracy gains are achieved while retaining a clear computational advantage over the detailed mechanisms. The same pattern appears in NUIG\_2024, where the optimized skeletal model yields speedups of about 1.28$\times$ for IDT and 3.05$\times$ for LFS relative to the parent model. It is worth noting that the absolute computational cost is not determined only by the numbers of species and reactions. In particular, the NUIG-based mechanisms show a relatively high IDT time cost compared with some mechanisms of comparable or even larger size. This behavior is consistent with the strong chemical stiffness reported for NUIG-based \ce{NH3}/\ce{H2} kinetics~\cite{guan2025reduced}, which can impose more restrictive time integration and Jacobian-solver requirements during homogeneous autoignition calculations. Therefore, a mechanism with fewer species may still be more expensive if its chemical source terms lead to a stiffer integration problem. The smaller IDT speedup obtained for NUIG$_{op}$ is also consistent with this interpretation: homogeneous autoignition remains dominated by stiff chemical integration even after reduction. By contrast, LFS calculations couple chemistry, transport, and flame-structure resolution, so reducing species and reactions provides larger savings. Across all seven mechanisms, most speedup comes from reduction, while DeePMO leaves runtime nearly unchanged because it updates only Arrhenius parameters without changing the reduced species and reaction sets. The corresponding changes in mechanism size for the seven ammonia models are summarized in Fig.~S1. Taken together, these results show that the workflow is not mechanism-specific and offers a robust, transferable route to accurate, efficient skeletal mechanisms across ammonia combustion models of different sizes, structures, and stiffness characteristics.

\section{Cross-Model Reduction Reveals Convergent Kinetic Backbones\label{sec:backbone}} \addvspace{10pt}

Beyond reduction and optimization, this section shifts focus to structural analysis of kinetic mechanisms. Although detailed models differ because of some model-specific pathways, these differences often contract under shared predictive targets. The resulting rise in cross-model similarity suggests that retrospective reduction can reveal a latent \textbf{consensus kinetic backbone} that is less visible in full mechanisms. We examine this backbone for ammonia, then methane as an external corroboration case, and finally mixed-fuel \ce{CH4}/\ce{NH3} systems.

\subsection{A Shared N--H--O Backbone Emerges Across Simplified Ammonia Mechanisms} \addvspace{10pt}

We reuse the same seven ammonia mechanisms to examine structural convergence after reduction, combining network-topology visualization with quantitative similarity analysis. Here, we define the \textbf{backbone} as the set of species retained across most simplified ammonia mechanisms and the interconnecting reactions among them. Because reduction is driven by the prescribed IDT/LFS-oriented targets and the carbon-free \ce{NH3}/\ce{H2} condition domain, we refer to this structure as a \emph{target-conditioned} convergent backbone: it captures the chemistry repeatedly retained under a common modeling objective, rather than a universal minimal mechanism for all ammonia regimes.

\begin{figure*}
\centering
\includegraphics[width=\linewidth]{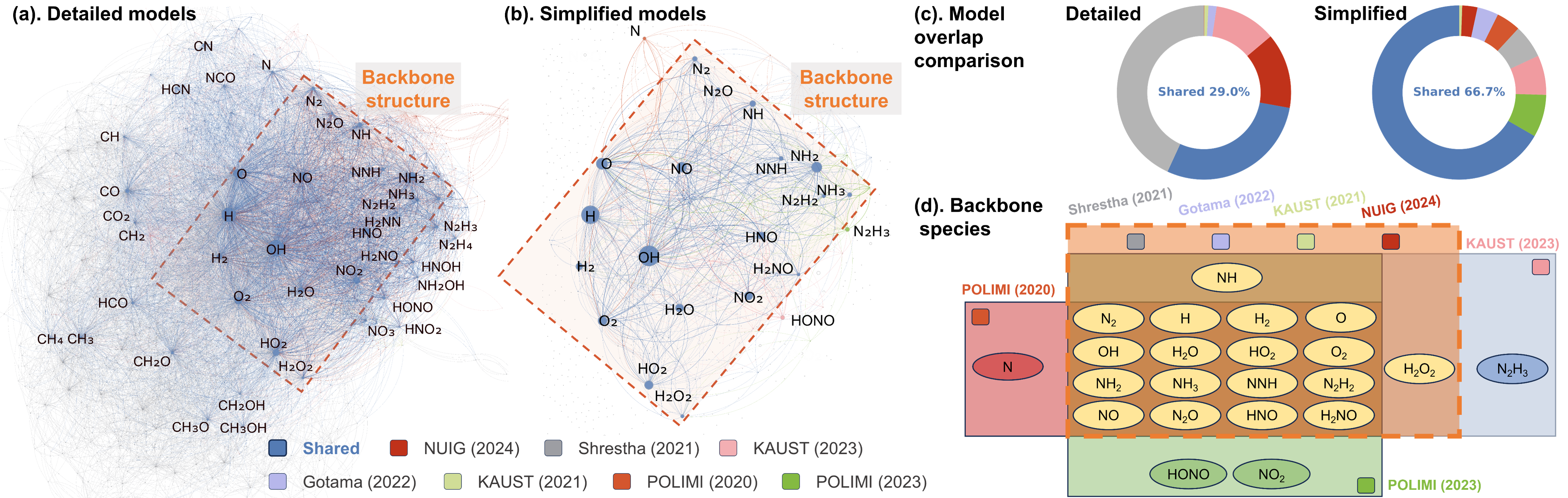}
\vspace{3pt}
\caption{\footnotesize Species--reaction network comparison for seven ammonia mechanisms~\cite{zhu2024combustion,shrestha2021experimental,zhang2023combustion,zhang2021combustion,gotama2022measurement,stagni2023low,stagni2020experimental} before and after reduction. Panels (a) and (b) show the detailed and simplified network topologies, respectively, visualized in Gephi~\cite{bastian2009gephi}. Blue nodes and edges denote elements shared across multiple models, whereas model-specific elements are color-coded. Panel (c) quantifies the proportions of shared and model-specific pathways in the detailed and simplified mechanisms. Panel (d) highlights the backbone species of the simplified ammonia mechanisms (orange box), defined as the set of species retained in most models together with the interconnecting reactions among them.}
\label{fig:backbone}
\end{figure*}

Figure~\ref{fig:backbone}a--b shows a clear topological contraction from the detailed to the simplified level. The original mechanisms form expansive and highly entangled species--reaction graphs, with numerous model-specific branches distributed around the shared core. After reduction, however, the networks collapse toward a much more compact structure centered on the N--H--O radical pool---including \ce{H}, \ce{O}, \ce{OH}, \ce{NH}, \ce{NH2}, and \ce{HO2}---together with a small set of key nitrogen intermediates such as \ce{NNH}, \ce{HNO}, and \ce{N2H2}. Although the detailed models differ substantially in size and local branching patterns, their simplified counterparts exhibit a visibly stronger structural consensus.

\begin{figure}[!ht]
\centering
\includegraphics[width=\linewidth]{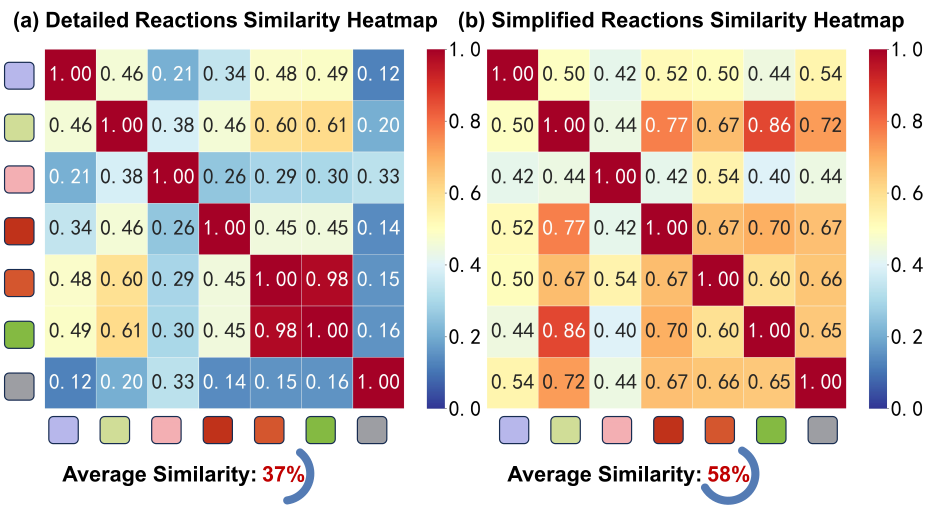}
\caption{\footnotesize Pairwise reaction-set similarity among ammonia mechanisms, measured by the Jaccard index. (a) Detailed mechanisms. (b) Simplified mechanisms. Reduction substantially increases cross-model structural similarity.}
\label{fig:reaction_similarity}
\end{figure}

This convergence is also quantitatively clear. As summarized in Fig.~\ref{fig:backbone}c, the fraction of shared reaction pathways increases from \textbf{29.0\%} in the detailed mechanisms to \textbf{66.7\%} in the simplified ones. Consistently, pairwise Jaccard similarity over reaction sets (Fig.~\ref{fig:reaction_similarity}) rises from an average of \textbf{37\%} before reduction to \textbf{58\%} after reduction. At the species--reaction level, the simplified ammonia mechanisms exhibit a common backbone containing \textbf{18 species} and their interconnecting reactions (Fig.~\ref{fig:backbone}d). These three complementary indicators---global overlap, pairwise similarity, and backbone size---point to the same conclusion: reduction systematically compresses model-specific structural diversity and exposes a common kinetic core.

This convergence is the central scientific finding of this work. The convergent ammonia backbone is not imposed \textit{a priori} by manual design; rather, it emerges independently when multiple detailed models are reduced under the same predictive constraints. Retrospective reduction therefore reveals a consensus kinetic domain in ammonia combustion chemistry: a limited set of pathways repeatedly retained as functionally essential. This does not imply that the parent detailed mechanisms are interchangeable across all regimes; instead, it indicates that, for the target set considered here, much of the model-to-model discrepancy lies in peripheral sub-networks that are preferentially removed during reduction, while the simplified mechanisms preserve the same N--H--O-centered backbone. Because the backbone is target-conditioned, its membership adapts to the modeling objective: when PSR and \ce{NO_x}/\ce{N2O} targets are weighted more heavily, emissions-relevant species such as \ce{NO2} and HONO are additionally retained, as illustrated by the 21-species variant in the Supplementary Material. This sensitivity to the chosen targets is an intended feature of the framework rather than a deficiency of the reduction.

\subsection{Beyond Pure Ammonia: Backbone Evolution and C--N Cross-Talk in \ce{CH4}/\ce{NH3} Blends} \addvspace{10pt}

To test the generality of the convergence observed above, we first applied the same DeePMR + DeePMO pipeline to six representative methane mechanisms: GRI 3.0\cite{frenklach1999world}, Konnov (2009)\cite{konnov2009implementation}, San Diego (2014/2016)\cite{mechanism2014chemical,diegochemical}, FFCM-1\cite{smith2016foundational}, and Glarborg (2018)\cite{glarborg2018modeling}. As detailed in the Supplementary Material (Figs.~S2 and S3), the reduced methane mechanisms also contract toward a conserved \ce{C1}--\ce{C2} core, with shared-pathway fraction rising from 22.3\% to 31.5\% and average pairwise Jaccard similarity from 21\% to 38\% after reduction. This weaker but systematic convergence confirms that reduction-driven backbone emergence is not unique to ammonia, while the stronger convergence observed for ammonia remains the primary finding of this study.

Having established backbone convergence in both ammonia and methane individually, we now turn to the more challenging and practically important \ce{CH4}/\ce{NH3} blend regime, where carbon and nitrogen sub-networks interact directly and mechanism uncertainty is often amplified by C--N cross-talk. If the backbone concept is chemically meaningful rather than merely descriptive, it should remain informative in this transitional regime---and the manner in which the backbone transforms with composition should reveal the intrinsic nonlinearity of mixed-fuel kinetics.

\begin{figure*}[!t]
\centering
\includegraphics[width=\linewidth]{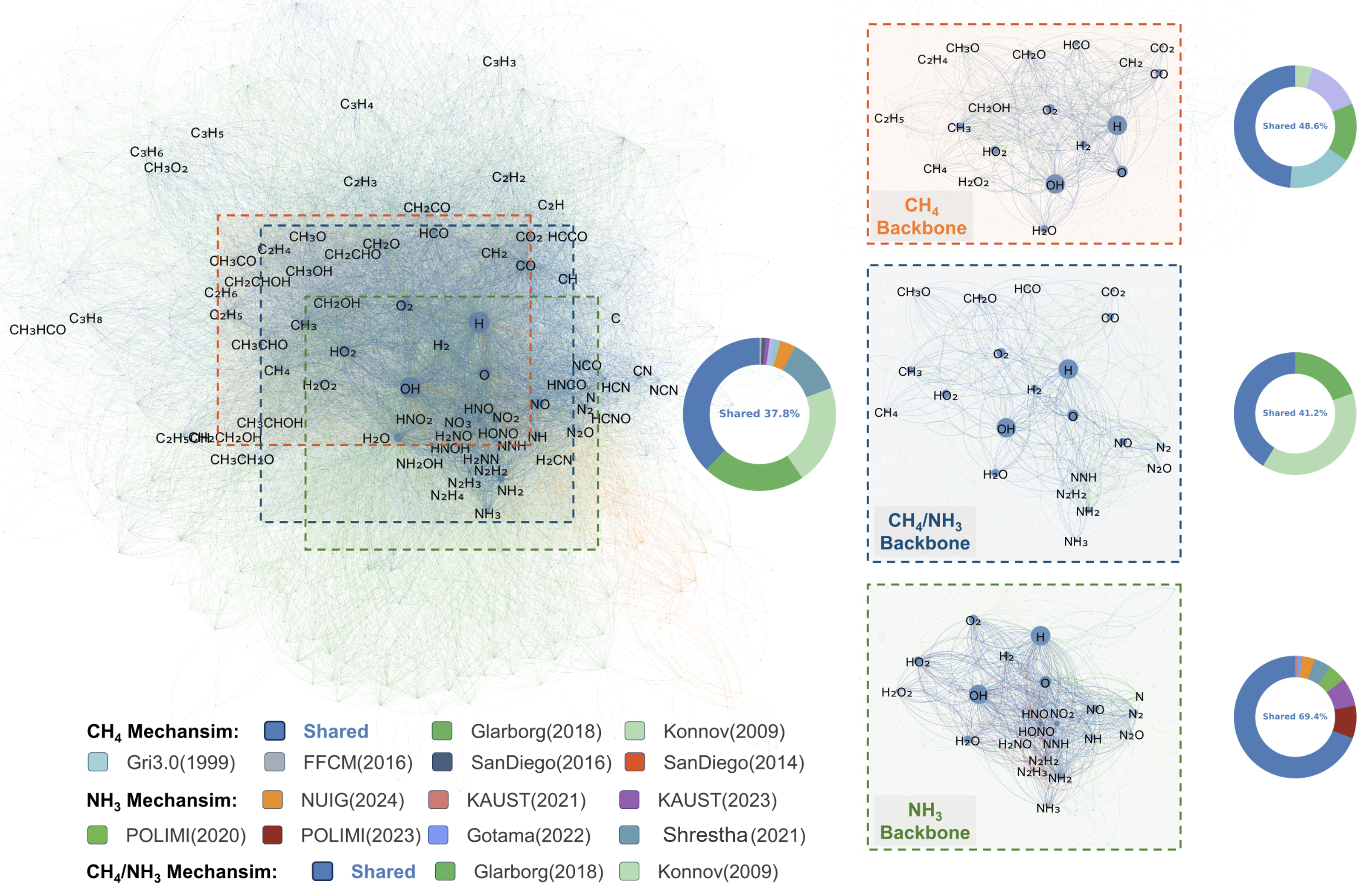}
\vspace{3pt}
\caption{\footnotesize Evolution of the consensus backbone across \ce{CH4}/\ce{NH3} fuel regimes. The topology shifts from a \ce{C1}--\ce{C2}-dominated carbon core to an N--H--O-dominated ammonia core, while the intermediate blend exhibits a reorganized mixed backbone with recurrent C--N coupling motifs. The blended case shown here corresponds to equimolar \ce{NH3}/\ce{CH4}.}
\label{fig:backbone_evolution}
\end{figure*}

Figure~\ref{fig:backbone_evolution} shows that the consensus backbone is not fixed but evolves continuously with fuel composition. As the mixture shifts from pure \ce{CH4} to pure \ce{NH3}, the simplified network transitions from a carbon-dominated \ce{C1}--\ce{C2} core toward an N--H--O-dominated core. Crucially, the intermediate-blend backbone is \textbf{not} a simple superposition of the two pure-fuel end-member structures. Instead, it reorganizes into a qualitatively distinct mixed topology: some carbon and nitrogen pathways remain tightly coupled while many peripheral branches from both sub-networks are discarded, and entirely new cross-link channels emerge that are absent in either pure-fuel backbone. This nonlinear reorganization reflects the inherent complexity of multi-fuel combustion chemistry, where the interaction between \ce{C}-- and \ce{N}--containing species creates coupling pathways that cannot be predicted from the individual fuel backbones alone.

Within this evolving structure, several classes of C--N cross-talk chemistry are recurrently preserved across different modeling traditions, including HCNO/HNCO-related intermediates and \ce{CH3}--\ce{NH_x} coupling motifs. These cross-family channels---which we term \textit{candidate consensus bridges}---repeatedly survive reduction despite originating from independently developed mechanisms, suggesting that they capture physically essential inter-fuel coupling rather than model-specific artifacts. Their persistent retention highlights a key challenge for mixed-fuel mechanism development: the kinetic backbone of a blend cannot be assembled by simply merging the backbones of its constituent fuels; instead, the cross-talk pathways must be explicitly resolved and validated.

This observation substantially broadens the role of the retrospective reduction framework. Beyond compressing detailed mechanisms into predictive skeletal models, it reveals how the shared kinetic core dynamically reconfigures with fuel composition and identifies which C--N coupling pathways are most robustly retained across models. For ammonia, this yields a well-defined N--H--O backbone; for mixed fuels, it provides a principled strategy for prioritizing the uncertain cross-link chemistry that governs blend-specific combustion behavior.

\section{Interpretable Sensitivity Analysis via the DeePMO-Trained DNN Surrogate\label{sec:sensitivity}}
\addvspace{10pt}

Reaction sensitivity analysis is central to mechanism diagnosis. Here, we show that the DNN surrogate trained during DeePMO can be reused directly for reaction-level sensitivity analysis without additional retraining. We stress that this reuse is not proposed as a faster alternative to conventional perturb-and-simulate analysis; rather, because the surrogate is the same response surface already trained for optimization, its sensitivities are evaluated under the same targets, weights, and conditions used for optimization and therefore provide an objective-consistent diagnostic of the optimization landscape. This surrogate is not introduced as an independently trained sensitivity-analysis model. Instead, it is the DeePMO response surface already trained for kinetic-parameter optimization. Because this differentiable mapping connects the Arrhenius pre-exponential-factor vector to multiple combustion targets, its Jacobian with respect to the kinetic parameters naturally provides reaction-level sensitivity information. In this sense, the sensitivity analysis is a structural byproduct of the optimization-trained response surface, rather than an additional surrogate-modeling task.

To assess this strategy, we compare two routes: (i) conventional perturb-and-simulate analysis based on repeated Cantera integrations with \(\pm 1\%\) perturbations in Arrhenius parameters, and (ii) surrogate-based analysis using the trained DNN. Sensitivities for ignition delay time (\(s_{ij}^{\mathrm{IDT}}\)) and laminar flame speed (\(s_{ij}^{\mathrm{LFS}}\)) are defined as
\begin{equation}
    s_{ij}^{\mathrm{IDT}} = \frac{\ln(\mathrm{IDT}_{i,j}^{'}) - \ln(\mathrm{IDT}_{i,j})}{\ln(1+\delta)}
\end{equation}
\begin{equation}
    s_{ij}^{\mathrm{LFS}} = \frac{\mathrm{LFS}_{i,j}^{'} - \mathrm{LFS}_{i,j}}{\delta \cdot \mathrm{LFS}_{i,j}}
\end{equation}
where \(\delta = 0.01\) is the perturbation amplitude.

\begin{figure}[!t]
    \centering
    \includegraphics[width=0.92\linewidth]{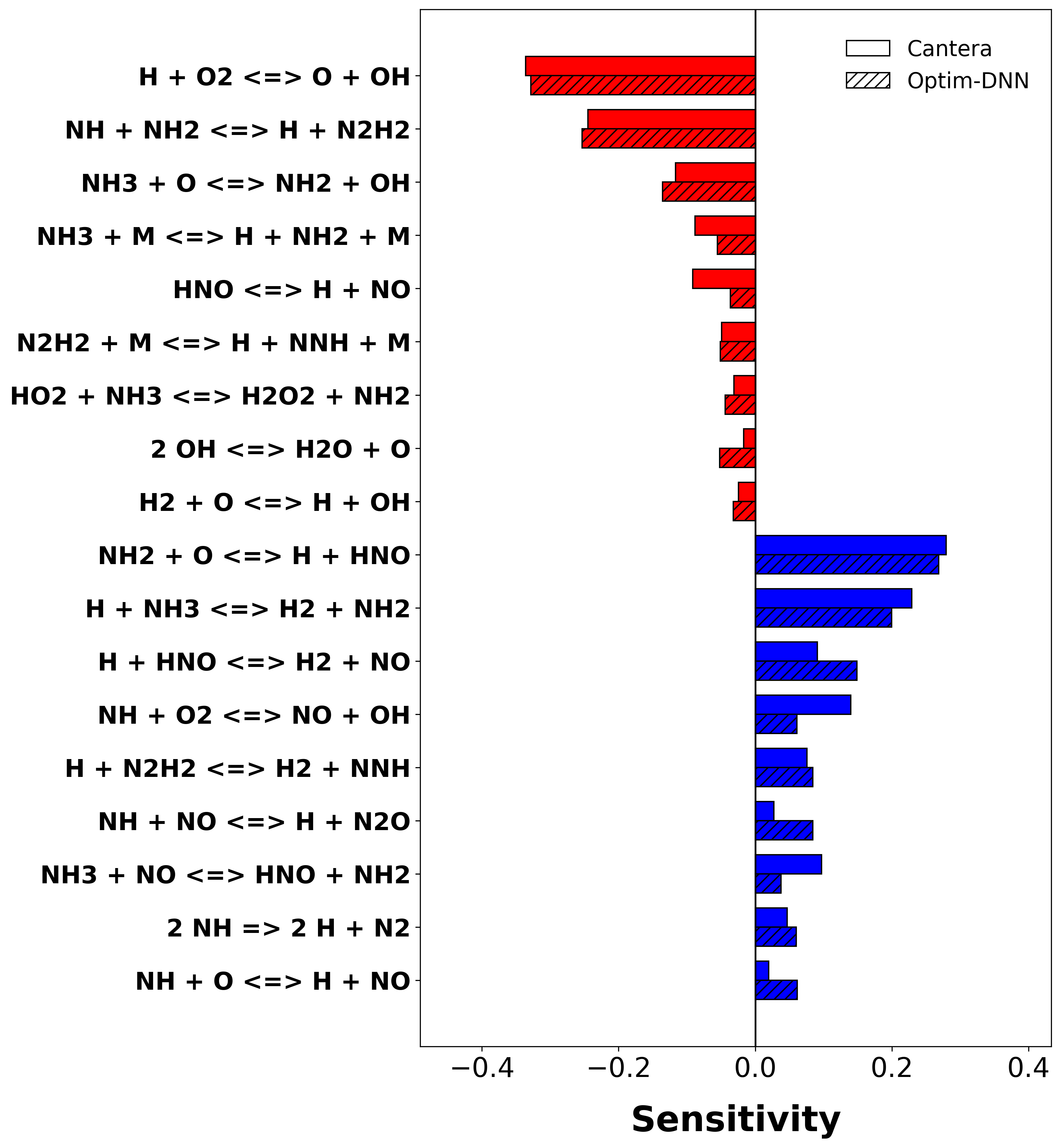}
    \caption{Comparison of normalized IDT sensitivity coefficients obtained from Cantera and the reused Optim-DNN surrogate for a representative pure-\ce{NH3} combustion condition ($T=1987$~K, $p=1.51$~atm, $\phi=1.0$). Each reaction is represented by two bars. Negative sensitivities indicate ignition-promoting reactions, for which increasing the reaction rate shortens the ignition delay time, whereas positive sensitivities indicate ignition-inhibiting reactions. For clarity, only the most important promoting and inhibiting elementary reactions are shown.}
    \label{fig:sensitivity_bar}
\end{figure}

We first examine a representative pure \ce{NH3} condition to test whether the surrogate can recover the local reaction ranking obtained from direct simulations. As shown in Fig.~\ref{fig:sensitivity_bar}, the DNN-derived sensitivity spectrum closely matches the Cantera reference in both sign structure and dominant-reaction ordering. In particular, both methods identify \ce{H + O2 -> O + OH} (R9) as the leading promoting reaction for reactivity and \ce{NH2 + O -> H + HNO} (R38) as the strongest inhibiting channel under this condition. Although quantitative deviations remain for some secondary reactions (particularly those with small absolute sensitivity coefficients), the surrogate clearly preserves the mechanistic hierarchy that is most relevant for mechanistic interpretation and model refinement.

Having established agreement at the single-condition level, we next evaluate whether the surrogate can recover broader mechanistic trends across the full test space. Sensitivities are therefore computed for 50 operating conditions and grouped into seven representative regimes (Table~\ref{tab:sensitivity_combined}). For each group, characteristic promoting and inhibiting reactions are extracted from the averaged normalized sensitivities.

\begin{table*}[tb]
\footnotesize
\centering
\caption{Operating condition groups and characteristic reactions for sensitivity analysis.}
\label{tab:sensitivity_combined}
\begin{tabular}{lcccc|ll}
\hline
\multicolumn{5}{c|}{\textbf{Operating Conditions}} & \multicolumn{2}{c}{\textbf{Characteristic Reactions}} \\
\hline
Group & T (K) & P (atm) & \(\phi\) & Fuel & ID & Reaction Formula \\
\hline
IDT-1 & 1000 & 20 & 0.5 & 80\% NH\(_3\)/20\% H\(_2\) & R9 & H+O\(_2\)\(\rightarrow\)O+OH \\
IDT-2 & 1000 & 20 & 1.0 & 80\% NH\(_3\)/20\% H\(_2\) & R49 & NH+NH\(_2\)\(\rightarrow\)H+N\(_2\)H\(_2\) \\
IDT-3 & 1000 & 20 & 1.5 & 80\% NH\(_3\)/20\% H\(_2\) & R32 & HO\(_2\)+NH\(_3\)\(\rightarrow\)H\(_2\)O\(_2\)+NH\(_2\) \\
IDT-4 & 1626--2015 & 11 & 0.5 & NH\(_3\) & R30 & NH\(_3\)+O\(\rightarrow\)NH\(_2\)+OH \\
IDT-5 & 1987--2489 & 1.4 & 1.0 & NH\(_3\) & R26 & H+O\(_2\)(+M)\(\rightarrow\)HO\(_2\)(+M) \\
LFS-1 & 298 & 2.0 & 0.6--1.5 & NH\(_3\) & R43 & HO\(_2\)+NH\(_2\)\(\rightarrow\)NH\(_3\)+O\(_2\) \\
LFS-2 & 298 & 1.0 & 0.7--1.5 & 65--85\% NH\(_3\)/15--35\% H\(_2\) & R38 & NH\(_2\)+O\(\rightarrow\)H+HNO \\
\hline
\end{tabular}
\end{table*}

\begin{figure}[!t]
    \centering
    \includegraphics[width=0.92\linewidth]{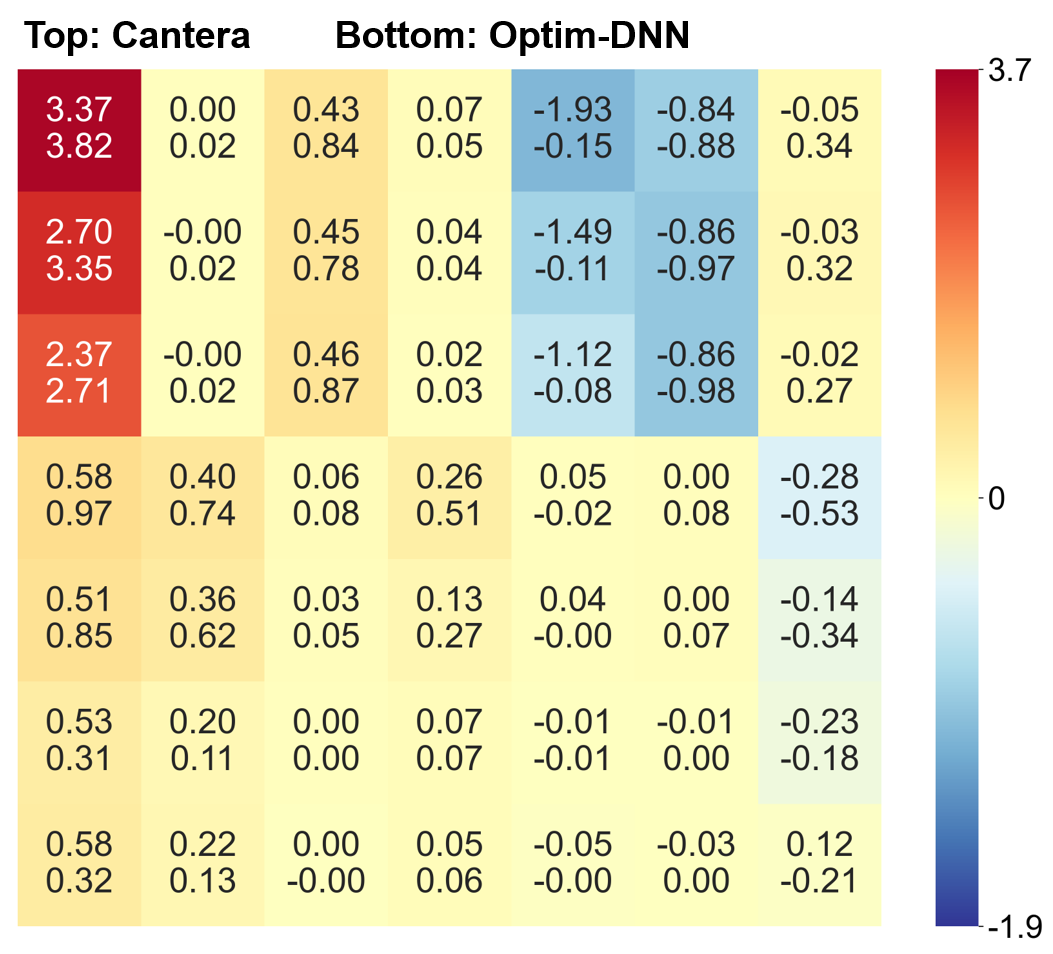}
    \caption{Condition-dependent normalized IDT sensitivity coefficients obtained from Cantera and the reused Optim-DNN surrogate. Each cell contains two values: the upper value denotes the Cantera sensitivity, and the lower value denotes the Optim-DNN sensitivity. The color indicates the overall sensitivity level and sign, with red and blue corresponding to positive and negative sensitivities, respectively. The figure demonstrates that the reused Optim-DNN surrogate captures the major condition-dependent reaction-sensitivity trends obtained from direct Cantera perturbation calculations.}
    \label{fig:sensitivity_heatmap}
\end{figure}

Figure~\ref{fig:sensitivity_heatmap} shows that the surrogate reproduces the dominant cross-condition sensitivity structure of the conventional method with good overall fidelity. In both approaches, the seven representative reactions consistently span the central N--H--O kinetic space, but their relative importance shifts systematically across regimes. High-temperature ignition conditions are primarily controlled by R9, reflecting the familiar importance of chain branching through \ce{H + O2 -> O + OH}. By contrast, R26 and R43 become more influential in regimes where radical termination is more competitive, while R30 gains prominence in conditions where nitrogen-oxidation pathways play a stronger governing role. The progression from R26/R43-dominated behavior in H\(_2\)-containing blends (IDT-1 to IDT-3) toward R30-associated control in neat ammonia regimes (IDT-4 to LFS-1) is chemically consistent and confirms that the surrogate captures not only local sensitivities but also the broader reorganization of pathway importance across operating conditions.

Because the Jacobian is obtained directly from the already-trained DeePMO response surface, this sensitivity analysis requires neither an additional sensitivity-specific surrogate nor a separate kinetic-simulation campaign. We emphasize that it is not proposed as a faster replacement for conventional perturb-and-simulate or adjoint-based methods; for a one-time analysis at a few conditions, direct perturbation remains straightforward and sufficient. Its value is instead that the sensitivities are evaluated under the same target vector, weighting, loss formulation, and condition domain used for rate optimization, providing an objective-consistent diagnostic of which rate parameters govern the DeePMO optimization landscape. The agreement with Cantera perturbation sensitivities therefore serves as an interpretability check confirming that the trained response surface preserves the dominant reaction hierarchy.

\section{Conclusion\label{sec:conclusion}}\addvspace{10pt}

This work introduces a retrospective DeePMR + DeePMO framework to extract consensus chemistry from independently developed combustion mechanisms. Applied under a common protocol to seven leading \ce{NH3} and \ce{NH3}/\ce{H2} models, it yields four main findings.

First, the workflow provides a robust route to accurate, efficient skeletal mechanisms. For NUIG\_2024, it produces an 18-species optimized model (NUIG$_{op}$) that reduces neat-\ce{NH3} IDT MRE from 39.67\% to 18.32\%, preserves LFS fidelity, and delivers moderate but consistent speedups of 1.28$\times$ (IDT) and 3.05$\times$ (LFS), the modest IDT gain reflecting the already compact and stiffness-limited NUIG\_2024 parent.

Second, cross-mechanism analysis reveals a target-conditioned convergent N--H--O backbone emerging across all seven simplified ammonia models: shared-pathway fraction rises from 29\% to 67\%, and pairwise Jaccard similarity from 37\% to 58\%. This 18-species, interconnected backbone is not imposed by design but emerges under common predictive constraints, supporting a shared kinetic foundation in \ce{NH3}/\ce{H2} combustion.

Third, in \ce{CH4}/\ce{NH3} blends, the backbone evolves nonlinearly with composition: it is not a simple union of pure-fuel \ce{C1}--\ce{C2} and N--H--O cores, but a reorganized mixed topology with recurrent C--N cross-talk channels (e.g., HCNO/HNCO intermediates, \ce{CH3}--\ce{NH_x} coupling). These persistent cross-links identify essential inter-fuel coupling for mixed-fuel mechanism development.

Finally, the DeePMO-trained DNN surrogate can be reused for multi-objective sensitivity analysis, reproducing the dominant reaction rankings of conventional perturb-and-simulate analysis. Because the sensitivities are obtained from the Jacobian of the optimization-trained response surface under the same targets and conditions used for optimization, this analysis provides an objective-consistent, interpretable reaction-level diagnostic of the learned parameter--response mapping rather than a standalone replacement for conventional sensitivity methods.

The identified backbone is target-conditioned, i.e.\ conditioned on the target observables (IDT, LFS) and thermodynamic ranges considered. The present 18-species NUIG$_{op}$ mechanism is therefore best regarded as an IDT/LFS-oriented compact skeletal mechanism; for quantitative \ce{NO_x}/\ce{N2O} prediction, the same workflow should be reweighted toward PSR and emissions-related targets, as illustrated by the 21-species variant in the Supplementary Material. Likewise, pyrolysis-dominated and carbon-containing systems lie outside the present target domain, and the 18-species backbone should not be applied to such regimes without adding the corresponding targets, validation data, and re-optimization. Because the H/O core reactions are also optimized within the \ce{NH3}/\ce{H2} target set, NUIG$_{op}$ should not be used as a standalone pure-\ce{H2} mechanism without additional validation or re-optimization for pure-\ce{H2} combustion. Nevertheless, the consistent convergence across seven independently developed mechanisms supports retrospective reduction as a principled strategy for distilling shared kinetic foundations and guiding future model development in carbon-free and transitional fuel systems.

\acknowledgement{CRediT authorship contribution statement} \addvspace{10pt}

{\bf Yuntian Zhou}: Designed research; performed research; analyzed data; drafted and revised the manuscript.
{\bf Pengxiao Lin}: Designed research; developed codes; analyzed data.
{\bf Zhiwei Wang}: Designed research; developed codes.
{\bf Zhi-Qin John Xu}: Supervision; resources.
{\bf Tianhan Zhang}: Designed research; supervision; revised the manuscript.
{\bf Zheng Chen}: Resources; supervision; revised the manuscript.

\acknowledgement{Declaration of competing interest} \addvspace{10pt}
There is no competing interest.

\acknowledgement{Acknowledgments} \addvspace{10pt}
This work is sponsored by the National Natural Science Foundation of China (Nos. 92470127, 52425604).

\footnotesize
\baselineskip 9pt

\clearpage

\bibliographystyle{proci}
\bibliography{references}
\end{document}